\pdfoutput=1
\documentclass[letterpaper,twocolumn,10pt]{article}
\usepackage{usenix}
\usepackage{amsmath,amssymb,amsfonts,amsthm,mathtools}
\usepackage{graphicx}
\usepackage{booktabs}
\usepackage{microtype}
\usepackage{xcolor}
\usepackage{algorithm,algpseudocode}
\usepackage{url}
\usepackage{tabularx}

\hypersetup{hypertexnames=false}
\usepackage[skip=2.5pt]{caption}

\newcommand{\sysname}{\mbox{AttnEx}}
\graphicspath{{figures/}}
\title{\Large \bf \sysname: Sparse-Attention Indexing with \mbox{Per-Layer Head Allocation and Streaming Top-$k$}}
\author{{\rm Dongfang Zhao (dzhao@uw.edu)}}

\begin{document}

\maketitle

\begin{abstract}
Trainable sparse attention reduces long-context inference cost by using a multi-head indexer to select a fixed number of keys $k$ per query in each layer. The indexer still scores every preceding key with a uniform head count, making long prefill compute-intensive, and its score matrix competes with the key-value (KV) cache for GPU memory. Existing methods reduce scoring through cross-layer reuse or coarse block filtering, but either can miss relevant keys. Attention Express (\sysname) sizes each layer's indexer by its attention coverage, the share of attention probability mass captured by the selected keys. \sysname\ also fuses key scoring with exact top-$k$ selection and writes only surviving candidates. With about 15 heads per layer instead of 64 in DeepSeek-V3.2 and 32 in GLM-5.1, \sysname\ keeps quality comparable to the original indexers on eight 128K-token benchmarks. In vLLM on eight H200 GPUs, \sysname\ speeds up time to first token (TTFT) by up to $1.52\times$ within the native context windows and $1.76\times$ at 1M tokens under the default 512~MB score-matrix budget.
\end{abstract}

\section{Introduction}
\label{sec:intro}
Long-context inference has become central to language model serving as applications such as multi-turn dialogue, repository-level coding, and document analysis require context windows beyond 100K tokens~\cite{deepseek2025v32,glm2026glm5}. Processing such long prompts is expensive because dense self-attention scales quadratically with sequence length~\cite{vaswani2017attention,dao2022flashattention}. Sparse attention reduces this cost by restricting each query to the top $k$ most relevant preceding keys. However, inference-time key pruning~\cite{tang2024quest,jiang2024minference} avoids retraining at the cost of accuracy on fine-grained retrieval and aggregation, whereas training over coarse key blocks~\cite{yuan2025nsa,lu2025moba} gives up token-level precision. DeepSeek Sparse Attention (DSA) in DeepSeek-V3.2~\cite{deepseek2025v32} therefore trains a lightweight multi-head indexer in every layer that scores all preceding keys and passes the top $k$ keys to the attention of that layer; GLM-5.1~\cite{glm2026glm5} adopts the same indexer design. As a result, attention reads only $k$ keys per query, whereas the indexer still reads every preceding key.

\begin{figure}[t]
\centering
\includegraphics[width=\columnwidth]{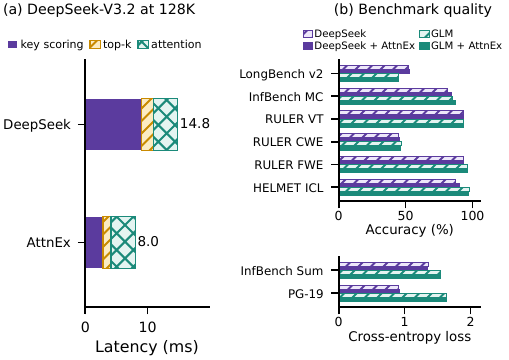}
\caption{Sparse-attention indexer latency and quality.}
\label{fig:opener}
\end{figure}

Once attention is sparse, the indexer becomes the compute bottleneck of long-context prefill. Each indexer head computes one query vector per token and scores every preceding key with that vector; consequently, the scoring cost grows quadratically with sequence length and linearly with the head count. Production models use one head count in every layer, namely 64 heads in DeepSeek-V3.2~\cite{deepseek2025v32} and 32 in GLM-5.1~\cite{glm2026glm5}, because changing that count would require repeating indexer training over nearly one trillion tokens. Figure~\ref{fig:opener}(a) shows the resulting cost on one layer of DeepSeek-V3.2 at 128K tokens on an H100 GPU. Specifically, sparse attention takes 3.9~ms, whereas FP8 key scoring with DeepGEMM~\cite{deepseek2025deepgemm} takes 9.0~ms and two-pass top-$k$ selection in vLLM~\cite{kwon2023vllm} adds 1.9~ms. The indexer therefore accounts for 74\% of the measured attention time at this length.

In addition, the FP32 score matrix that the indexer writes before top-$k$ selection competes with the key-value (KV) cache for GPU memory. vLLM~\cite{kwon2023vllm} bounds the score matrix with a default budget of 512~MB and splits each prefill chunk whose score matrix exceeds the budget into smaller groups of query rows, each of which reads all keys again and launches its own kernels. A larger budget avoids this splitting but takes GPU memory away from the KV cache. For example, when DeepSeek-V3.2~\cite{deepseek2025v32} serves 1M-token prompts on eight H200 GPUs, raising the budget from 512 to 8192~MB reduces KV-cache capacity from 3.07 to 2.43 requests of 1M tokens (Section~\ref{sec:eval-serving}). The score-matrix budget therefore trades prefill speed against KV-cache capacity.

Existing methods reduce the scoring work of the indexer through cross-layer reuse, block filtering, or head pruning. However, each of these methods loses keys that a layer needs. Specifically, IndexCache~\cite{bai2026indexcache} reuses the keys that an earlier layer selected, which can miss keys that a later layer needs. HISA~\cite{xu2026hisa} scores tokens only inside the blocks that pass a coarse filter, which can discard relevant keys before token-level refinement. Head pruning~\cite{michel2019sixteen} removes heads from a weighted sum that the original heads learned jointly, which degrades the key ranking. A remaining opportunity is to reduce the scoring work of every layer while each layer keeps capturing the attention mass that its original indexer captures.

Our insight is to size each layer's indexer by its \emph{attention coverage}, which is the share of attention probability mass that the $k$ selected keys capture. Coverage measures the loss of sparse selection directly, because the error of a sparse attention output grows at most linearly with the uncovered probability mass (Section~\ref{sec:coverage}). Moreover, the coverage that a head count achieves differs sharply between layers. The number of heads that a layer needs to approach the coverage of its original indexer varies by more than $10\times$ between layers of DeepSeek-V3.2~\cite{deepseek2025v32} and GLM-5.1~\cite{glm2026glm5} when the indexer of each layer is retrained with fewer heads. A uniform head count therefore spends scoring work on layers that saturate with a few heads, whereas other layers keep gaining coverage as heads are added.

We propose Attention Express (\sysname), which uses per-layer coverage to decide where extra indexer heads help most. Because repeating full indexer training is prohibitive, \sysname\ retrains only the query projections that produce the query vectors and the head weights that combine per-head scores, keeping the model weights outside the indexer and the FP8 key cache unchanged. Retraining every layer at five candidate head counts takes about eight H100 hours over 3.0M tokens, five orders of magnitude fewer tokens than the original indexer training. \sysname\ measures each layer's coverage at each count on held-out documents. The allocator repeatedly takes the step that gains the most coverage per added head until total coverage matches or exceeds that of the original indexers.

To run this per-layer indexer, \sysname\ fuses key scoring with exact top-$k$ selection in one FP8 kernel that supports 2, 4, 8, 16, 32, or 64 heads and keeps the score matrix out of GPU memory. In contrast, the FP8 scoring kernel of DeepGEMM~\cite{deepseek2025deepgemm} supports only 32 or 64 heads and writes the full FP32 score matrix to GPU memory. The fused kernel writes only the scores above a running lower bound on the $k$-th largest score; a second kernel then extracts the exact top $k$ from these candidates. Because the candidate buffer is far smaller than the score matrix, this fused mode fits many more query rows into each launch within the default 512~MB budget, which preserves the KV-cache capacity that a larger score-matrix budget would consume. Short prompts, whose score matrix splits into a few large groups, run in a modular mode that keeps the DeepGEMM scoring kernel and selects the top $k$ keys in one streaming pass over the scores of each query; with allocation, modular mode reduces the layer time in Figure~\ref{fig:opener}(a) from 14.8 to 8.0~ms.

We implement \sysname\ as a vLLM~\cite{kwon2023vllm} plugin and evaluate \sysname\ on DeepSeek-V3.2~\cite{deepseek2025v32} and GLM-5.1~\cite{glm2026glm5}. The allocated indexers keep quality comparable to the original indexers on eight 128K-token benchmarks with 15.6 and 15.2 heads per layer on average instead of 64 and 32 (Figure~\ref{fig:opener}(b)). On eight H200 GPUs, \sysname\ improves time to first token (TTFT) by $1.52\times$ at 160K tokens on DeepSeek-V3.2 and $1.25\times$ at 196K tokens on GLM-5.1, which are the native context windows of the two models (Figure~\ref{fig:serving}). At 1M tokens under the default 512~MB budget, \sysname\ in fused mode improves TTFT by $1.76\times$ and $1.28\times$. Because fused mode keeps the default budget, the KV cache retains room for three 1M-token requests (Figure~\ref{fig:memconc}), and fused mode finishes three such DeepSeek-V3.2 requests $1.49\times$ faster than the original indexer at 8192~MB.

In summary, this work makes the following contributions:
\begin{itemize}
  \item We characterize how the uniform head count and the FP32 score matrix of a sparse-attention indexer limit long-context prefill in compute and GPU memory, and how the head count that each layer needs varies by layer.
  \item We design a coverage-guided allocator that retrains query projections at candidate head counts and ranks increases by coverage gained per head under a total coverage-loss budget.
  \item We design fused FP8 scoring with exact top-$k$ selection over a running lower bound, which keeps the score matrix out of GPU memory.
  \item We implement \sysname\ as a vLLM plugin with a modular selection mode for short prompts and a fused mode for long prompts under a tight score-matrix budget.
  \item We evaluate \sysname\ on DeepSeek-V3.2 and GLM-5.1 with eight 128K-token benchmarks on NVIDIA H100 GPUs and with vLLM serving from 32K to 1M tokens on eight NVIDIA H200 GPUs.
\end{itemize}

\section{Background and Motivation}
\label{sec:background}

\subsection{Multi-Head Sparse-Attention Indexers}
\label{sec:dsa}

\begin{figure}[t]
\centering
\includegraphics[width=\columnwidth]{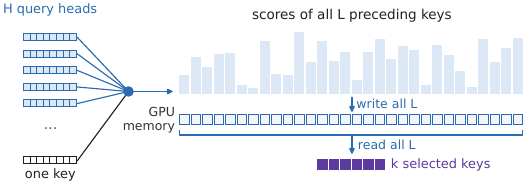}
\caption{Key scoring and top-$k$ selection in the indexer.}
\label{fig:dsa}
\end{figure}

At query position $t$, each of the indexer's $H$ heads, indexed by $j$, computes a query vector $\mathbf{q}_{t,j}$ and a scalar weight $w_{t,j}$. All indexer heads share the key vector $\mathbf{k}_s$ at key position $s$. Query and key vectors have dimension $d$, and rotary position embeddings (RoPE)~\cite{su2024roformer} apply to the first half of each vector. For scalar $x$, let $\mathrm{ReLU}(x)=\max\{0,x\}$. The index score $I_{t,s}$ for a causal key $s\le t$ is
\begin{equation}
I_{t,s} = \sum_{j=1}^{H} w_{t,j}\,\mathrm{ReLU}\!\left(\mathbf{q}_{t,j}^{\top}\mathbf{k}_s\right).
\label{eq:dsa}
\end{equation}
The query attends to the $k$ highest-scoring keys. DSA~\cite{deepseek2025v32} introduced this indexer for multi-head latent attention (MLA)~\cite{deepseek2024v2,deepseek2024v3}. DeepSeek-V3.2 and GLM-5.1~\cite{glm2026glm5} use $d=128$ and $k=2048$, with $H=64$ and $H=32$, respectively, in every layer. The production FP8 scoring kernel of DeepGEMM~\cite{deepseek2025deepgemm} supports these two head counts. For sequence length $L$, the scoring kernel writes an $L$-entry row per query to GPU memory for the top-$k$ kernel (Figure~\ref{fig:dsa}).

Training aligns the softmax of the index scores with $p_t$, the distribution over keys for query position $t$ averaged across attention heads, via Kullback-Leibler divergence~\cite{hinton2015distilling}. The model first freezes weights outside the indexer for dense warm-up, then trains jointly under sparse attention. DeepSeek-V3.2~\cite{deepseek2025v32} uses 2.1B warm-up tokens and 943.7B sparse-training tokens. To avoid repeating this training, we keep the model weights outside the indexer and the FP8 key cache frozen.

\subsection{Cost of the Indexer}
\label{sec:cost}

The indexer replaces quadratic dense attention with a smaller quadratic cost that still grows with $L^2$ and scales linearly with the number of indexer heads. Over a sequence of length $L$, Eq.~\eqref{eq:dsa} performs $H d$ multiply-accumulate operations for each of the $L^2/2$ causal token pairs, i.e., 8192 per pair at $H=64$ and $d=128$. In contrast, sparse attention performs work proportional only to $k$ keys per query, independent of $L$. Top-$k$ selection adds a further pass over all $L^2/2$ scores to rank preceding keys for every query. Beyond tens of thousands of tokens, these two $O(L^2)$ indexer stages dominate the sparse-attention layer.

The first stage, key scoring, makes prefill slower in proportion to $H$ but barely affects decoding. During chunked prefill, each key read from GPU memory is scored against thousands of queries, which makes tensor-core compute the bottleneck. In contrast, decoding scores one query per request at 62 multiply-accumulate operations per key-cache byte for $H=64$, far below the hundreds per byte that current GPUs need to saturate their compute, and therefore waits on key-cache reads instead.

The second stage, top-$k$ selection, costs GPU memory traffic that does not depend on $H$, because each score row is written to GPU memory and then read back twice. Because top-$k$ selection cannot finish until all preceding keys are scored, DeepGEMM~\cite{deepseek2025deepgemm} writes all $L$ scores per query to GPU memory in FP32, totaling 2~GiB for a 4096-query chunk at a 128K-token context length. The prefill top-$k$ kernel of vLLM~\cite{kwon2023vllm} then reads each score row twice: once to build a score histogram and a second time to gather the winning indices. Consequently, at 128K tokens, two-pass top-$k$ selection adds 1.9~ms atop 9.0~ms of FP8 key scoring (Figure~\ref{fig:opener}(a)). The share of two-pass selection in indexer latency grows once fewer heads shrink key scoring.

Besides this memory traffic, the score rows of a prefill chunk, i.e., its score matrix, occupy GPU memory that the KV cache could otherwise use. Serving engines therefore cap the score matrix of each prefill chunk at a byte budget, which defaults to 512~MB in vLLM~\cite{kwon2023vllm}. When the score matrix of a prefill chunk exceeds this budget, the indexer splits the chunk into smaller groups of query rows, each of which reads all keys again and launches its own kernels. Consequently, the number of groups grows linearly with context length, whereas raising the budget shrinks the KV cache and the number of long requests that fit in GPU memory. An indexer that never writes the score matrix to GPU memory largely avoids this trade-off.

\subsection{Capacity of the Indexer}
\label{sec:capacity}

The indexers of DeepSeek-V3.2~\cite{deepseek2025v32} and GLM-5.1~\cite{glm2026glm5} pay the key-scoring cost of Section~\ref{sec:cost} with the same $H$ in every layer, which wastes work if some layers can select the keys that attention needs with fewer heads. To tell whether a layer with fewer heads still selects these keys, we measure its attention coverage, i.e., the share of the attention distribution $p_t$ that falls on the $k$ selected keys. Coverage reflects output quality because the uncovered share bounds the difference between sparse and dense outputs (Section~\ref{sec:coverage}). To measure coverage with fewer heads, we retrain the query projections and head weights of every layer of \mbox{DeepSeek-V3.2} toward $p_t$ at candidate head counts on 128K-token inputs and compare each retrained indexer with the original 64-head indexer. As a control, retraining all 64 heads matches the original indexer within 0.02\%, which isolates the loss that results from reducing the head count.

\begin{figure}[t]
\centering
\includegraphics[width=\columnwidth]{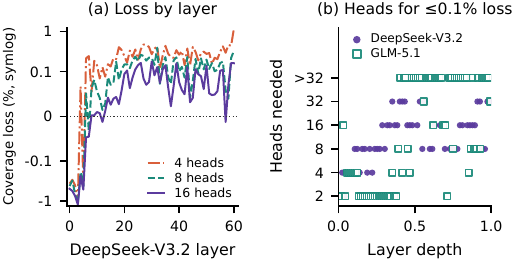}
\caption{Coverage loss and heads needed by layer.}
\label{fig:capprofile}
\end{figure}

These measurements show that the number of retrained heads required to match the coverage of the original indexer varies by more than $10\times$ across layers (Figure~\ref{fig:capprofile}). For example, in five of the first six layers of DeepSeek-V3.2~\cite{deepseek2025v32}, two to four retrained heads already exceed the coverage of the original indexer, whereas the final layer trails by 1.1\% at four heads and keeps gaining coverage up to 32 (Figure~\ref{fig:capprofile}(a)). Between these extremes, intermediate layers such as layer 40 gain little beyond eight heads. Over whole models, coming within 0.1\% of the original coverage requires 2 to more than 32 heads per layer on DeepSeek-V3.2 and more than 32 in 32 of the 78 layers of GLM-5.1~\cite{glm2026glm5} (Figure~\ref{fig:capprofile}(b)). A uniform head count therefore spends scoring work on saturated layers while leaving deep layers short of capacity.

\begin{figure*}[t]
\centering
\includegraphics[width=\textwidth]{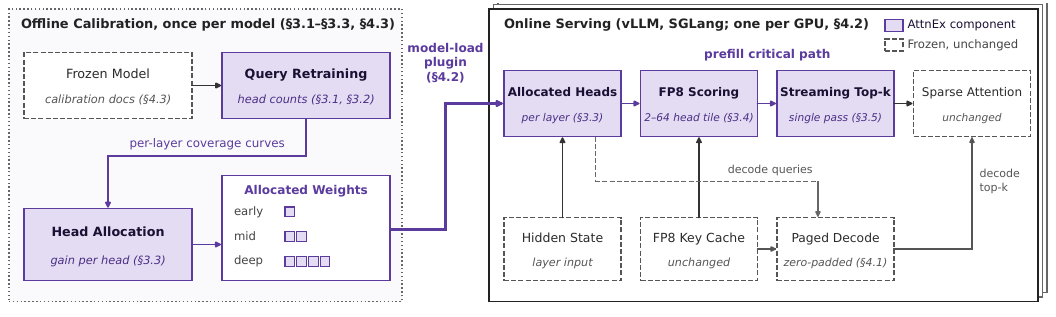}
\caption{Architecture of \sysname: offline per-layer calibration and online serving execution.}
\label{fig:overview}
\end{figure*}

\subsection{Limitations of Existing Approaches}
\label{sec:existing}

Existing methods do not exploit this uneven need for heads, and Table~\ref{tab:existing} compares these methods with \sysname\ on five requirements that only \sysname\ satisfies simultaneously. First, training-free selectors~\cite{tang2024quest,jiang2024minference} and block-sparse architectures~\cite{yuan2025nsa,lu2025moba} sacrifice either sparse training or token-level granularity, whereas original indexers~\cite{deepseek2025v32} pay for $H$ heads in every layer. Among indexer compressors, cross-layer reuse in IndexCache~\cite{bai2026indexcache} drops coverage when attended tokens shift across layers; similarly, HISA~\cite{xu2026hisa} can miss relevant tokens in blocks that fail the coarse filter. Finally, importance-based head pruning~\cite{michel2019sixteen} varies per-layer counts without retraining, yet loses coverage rapidly because original heads rank keys jointly through their weighted sum.

\begin{table}[t]
\centering
\caption{Properties of existing approaches and of \sysname.}
\label{tab:existing}
\footnotesize
\setlength{\tabcolsep}{2.2pt}
\begin{tabular}{@{}lccccc@{}}
\toprule
Approach & Token & Trained & Per-layer & Preserves & 1-pass \\
 & level & index & capacity & cov. & top-$k$ \\
\midrule
Training-free~\cite{tang2024quest,jiang2024minference} & $\times$ & $\times$ & $\times$ & -- & -- \\
Block-sparse~\cite{yuan2025nsa,lu2025moba} & $\times$ & $\checkmark$ & $\times$ & -- & -- \\
Original indexer~\cite{deepseek2025v32} & $\checkmark$ & $\checkmark$ & $\times$ & $\checkmark$ & $\times$ \\
IndexCache~\cite{bai2026indexcache} & $\checkmark$ & $\checkmark$ & $\times$ & $\times$ & $\times$ \\
HISA~\cite{xu2026hisa} & $\checkmark$ & $\checkmark$ & $\times$ & $\times$ & $\times$ \\
Head pruning~\cite{michel2019sixteen} & $\checkmark$ & $\checkmark$ & $\checkmark$ & $\times$ & $\times$ \\
\sysname\ (this work) & $\checkmark$ & $\checkmark$ & $\checkmark$ & $\checkmark$ & $\checkmark$ \\
\bottomrule
\end{tabular}
\end{table}

For top-$k$ selection, the second indexer stage in Section~\ref{sec:cost}, existing GPU top-$k$ kernels and KV-cache offloading systems still write the score matrix to GPU memory. In particular, exact multi-pass radix and histogram kernels in AIR top-$k$~\cite{zhang2023airtopk}, RadiK~\cite{li2024radik}, vLLM~\cite{kwon2023vllm}, and SGLang~\cite{zheng2024sglang} read full score rows from GPU memory at least twice, while KV-cache offloading systems such as ECHO~\cite{liu2026echo} overlap lossless host-to-GPU prefetching with indexing but leave the indexer and its exact top-$k$ selection unchanged.

These observations leave two challenges for an indexer that retains token-level selection and maintains coverage. First, the indexer must remove scoring work from layers that need little capacity without losing coverage in layers that need more, which no uniform head count achieves (Section~\ref{sec:capacity}). Second, the indexer must select the top-$k$ keys without writing the score matrix to GPU memory, because a materialized matrix either splits long prefill chunks into many small groups or shrinks the KV cache (Section~\ref{sec:cost}). \sysname\ addresses the first challenge with a coverage-guided allocator (Sections~\ref{sec:coverage}--\ref{sec:alloc}) and the second with fused top-$k$ selection (Sections~\ref{sec:anyhead}--\ref{sec:given}).

\section{Design}
\label{sec:design}

\sysname\ addresses the first challenge of Section~\ref{sec:existing} by assigning each layer only as many heads as its measured attention coverage warrants. Each layer's \emph{coverage curve} records its coverage loss relative to the original indexer at each tested head count. The allocator uses these measurements to add heads where they gain the most coverage per head until the total loss is within budget. The resulting counts reduce scoring work while retaining the ReLU scoring form of Eq.~\eqref{eq:dsa}. However, fewer heads leave the size of the score matrix unchanged, because key scoring still produces one score per preceding key. For this second challenge, fused scoring filters scores inside the scoring kernel and writes only the candidates for exact top-$k$ selection.

Offline (Figure~\ref{fig:overview}), calibration retrains query projections and head weights at each head count $m$ in the candidate set $M$, using query rows from the frozen model. It measures the coverage loss $f_l(m)$ on held-out rows for each layer $l$. The allocator chooses a head count $m_l$ per layer under a summed coverage-loss budget $B$. Each serving worker loads the corresponding projections and head weights alongside the frozen model weights and FP8 key cache. During prefill, \sysname\ selects keys in one of two modes, depending on how finely the score-matrix budget splits a prefill chunk. Modular mode handles short prompts by keeping the DeepGEMM~\cite{deepseek2025deepgemm} scoring kernel and reading each score row once in a streaming pass. Long prompts instead run in fused mode, which filters scores inside the scoring kernel and writes only candidates for final top-$k$ selection.

\subsection{Attention Coverage and Output Error}
\label{sec:coverage}

For a fixed query and attention head, let $p_s$ be the dense attention probability of key $s$ and $\mathbf{v}_s$ its value vector. The dense output is $\mathbf{o} = \sum_s p_s \mathbf{v}_s$. For the selected key set $S$, the \emph{coverage} $P(S) = \sum_{s \in S} p_s$ is the probability mass those keys capture. When $P(S)>0$, sparse attention renormalizes their probabilities to produce $\mathbf{o}_S = \sum_{s \in S} p_s \mathbf{v}_s / P(S)$.
The uncovered mass $1-P(S)$ controls the output error, measured in the Euclidean norm $\|\cdot\|$.
\begin{equation}
\|\mathbf{o} - \mathbf{o}_S\| \le 2\,(1 - P(S)) \max_s \|\mathbf{v}_s\| .
\label{eq:bound}
\end{equation}
Dropping keys removes weight $1-P(S)$, and renormalizing adds the same weight back to the retained keys. Each change moves the output by at most that weight times the largest value norm.

With a common bound on value norms, the same inequality bounds the mean per-head error using coverage under $p_t$, the retraining target at query position $t$. The \emph{coverage loss} $f_l(m)$ is the original indexer's mean coverage minus the $m$-head indexer's mean coverage on held-out queries in layer $l$. We compare allocations by summing these losses across layers, $\sum_l f_l(m_l)$. Equation~\eqref{eq:bound} bounds the error of each attention output separately.

\subsection{Measuring Coverage Loss by Head Count}
\label{sec:calib}

For each layer $l$ and candidate head count $m \in M$, \sysname\ retrains only the query projection and scalar head weights toward $p_t$, keeping the key projection, key normalization, and FP8 key cache identical to the original model. Frozen-model forward passes over calibration documents record the low-rank MLA query states, hidden states, and top probabilities of $p_t$ on sampled query rows. Each layer reads only its own frozen inputs, so retraining runs in parallel across layers and head counts.

After retraining, we measure one coverage loss $f_l(m)$ per layer and head count on held-out documents. Calibration uses books and multi-turn chats to cover diverse attention patterns. To limit training cost, we use five candidate head counts, $M=\{2,4,8,16,32\}$. Every loss is measured against the original $H$-head indexer, so $f_l(H)=0$. When $H$ lies in $M$, as for a 32-head indexer, the candidate at $H$ is the original indexer itself, with zero loss and no retraining. For a 64-head indexer, the largest candidate is 32 retrained heads, so every allocated layer runs at most half of the original heads.

\subsection{Allocation under a Coverage-Loss Budget}
\label{sec:alloc}

Scoring work scales with head count. We seek the fewest heads within a summed coverage-loss budget $B$.\predisplaypenalty=0
\begin{equation}
\min \sum_{l} m_l \quad \text{subject to} \quad \sum_{l} f_l(m_l) \le B, \;\; m_l \in M.
\label{eq:alloc}
\end{equation}\predisplaypenalty=10000
A zero budget requires at least the original total coverage, and a negative budget requires more.
For each layer $l$, the allocator compares steps between successive candidate counts. If a step gives at least as much coverage per added head as the preceding one, it merges the two by dropping the middle count. The remaining counts $h_l$ give decreasing gains per head. Starting from each layer's smallest count, Algorithm~\ref{alg:alloc} takes the step with the highest available gain per head until it meets the budget~\cite{fox1966marginal}.

\begin{algorithm}[t]
\caption{Allocation of heads under a budget $B$}
\label{alg:alloc}
\begin{algorithmic}[1]
\Require losses $f_l(m)$ for layers $l$ and $m \in M$, budget $B$
\Ensure a count $m_l$ for every layer
\For{every layer $l$}
\State $h_l \gets$ head counts after merging steps
\State $m_l \gets$ first count in $h_l$
\EndFor
\While{$\sum_l f_l(m_l) > B$ and some layer can advance}
\State $l^* \gets$ layer with the largest gain per added head
\State $m_{l^*} \gets$ next count of $h_{l^*}$
\EndWhile
\State \Return $(m_l)_l$
\end{algorithmic}
\end{algorithm}

The minimum head count lies between the totals before and after the step that meets the budget. Assuming a constant gain per head within a step gives an upper bound on coverage at skipped counts. By taking the largest gains first, the allocator reaches the best coverage under this bound after each step.
A max-heap stores each layer's next gain per head. For $n$ layers and $|M|$ candidate counts, allocation takes $O(n|M|\log n)$ time and $O(n|M|)$ space. The procedure reuses the curves across budgets and can use measured tile latency as the cost.

\subsection{Scoring with Variable Head Counts}
\label{sec:anyhead}

The allocator chooses each layer's head count from $M$, which includes counts below the 32 or 64 heads that the production DeepGEMM~\cite{deepseek2025deepgemm} kernel accepts (Section~\ref{sec:dsa}). To run smaller counts, \sysname\ packs multiple query rows into each matrix-multiply tile. A tile of width $N$ holds $N/m$ rows of $m$ query vectors each, sharing every loaded FP8 key tile across queries while keeping arithmetic proportional to $m$. DeepGEMM already packs rows this way with a fixed tile width of $N = 128$, and only a host-side check limits $m$ to 32 or 64. However, the kernel sums the heads of each query over groups of 8 accumulator columns, so the head count must be a multiple of 8. With the check relaxed, modular mode, which serves short prompts, runs the allocated counts $m \in \{8, 16, 32\}$ in DeepGEMM, which also keeps running the original 64-head indexer. Layers with 2 or 4 heads run in the 8-head kernel, with zero query vectors and zero weights in the unused head positions.

To remove this 8-head floor, the long-prompt fused mode narrows the tile to 16 query rows for $m \in \{2, 4\}$, a width of $N = 32$ or 64, and sums the heads of each query over fewer threads. Each thread block thus packs multiple query rows over shared FP8 keys without zero padding, and scoring arithmetic in fused mode scales linearly from the 64 heads of the original indexer down to 2 heads while maintaining key-cache reuse. The scores of each tile stay in registers, where the selection of Section~\ref{sec:given} filters the scores on chip instead of writing a score matrix to GPU memory.

\subsection{Single-Pass Top-$k$ Selection}
\label{sec:given}

\begin{figure}[t]
\centering
\includegraphics[width=\columnwidth]{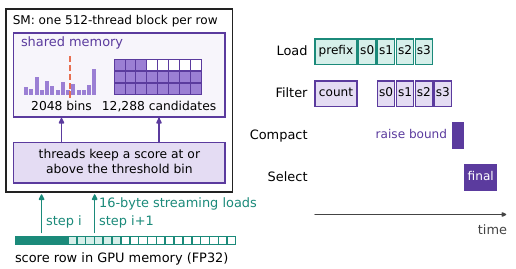}
\caption{Streaming top-$k$ on one streaming multiprocessor.}
\label{fig:streaming}
\end{figure}

After key scoring, the remaining cost is top-$k$ selection, for which conventional GPU kernels read each score row twice from GPU memory: once to build a value histogram and a second time to gather keys in the winning bins. However, any $k$ scores observed while streaming a score row already guarantee that the $k$-th largest score of the entire row is at least the smallest of those $k$ scores. The streaming top-$k$ kernel of \sysname\ maintains this running lower bound and reads each score row only once. A score below the bound cannot enter the top $k$, so the kernel drops that score immediately and keeps the remaining scores on chip as candidates. Figure~\ref{fig:streaming} maps this pipeline onto one 512-thread block per score row on a streaming multiprocessor (SM), overlapping loads of the next chunk with filtering of the current one.

The kernel tracks the bound with a histogram of score ranges instead of sorting the scores. The shared memory in the left box of Figure~\ref{fig:streaming} holds 2048 bins and a buffer of 12,288 candidates. The leading bits of the FP16 form of each score select one bin, so the bins order the scores by value. The \emph{threshold bin}, drawn as the dashed line, is the highest bin whose cumulative count from the top reaches $k$. No score in a lower bin can enter the top $k$, so the threshold bin serves as the running lower bound.

The timeline on the right of Figure~\ref{fig:streaming} follows one score row through four steps. In the Load and Filter rows, the block first reads and counts a prefix of a few thousand scores, which sets a tight threshold bin before any buffering starts. The later chunks s0 to s3 then stream in with 16-byte loads, and threads keep a score only if the score lies at or above the threshold bin. When the kept scores fill the buffer, the Compact step raises the bound to the updated threshold bin and discards the buffered entries below the new bound. After the last chunk, the Select step ranks only the retained candidates to return an exact top-$k$ for the computed scores. Every candidate above the final threshold bin belongs to the top $k$, and ranking the scores inside the threshold bin fills the remaining slots.

The modular and fused modes of Section~\ref{sec:design} differ only in where this filtering happens. Modular mode keeps the separate DeepGEMM~\cite{deepseek2025deepgemm} scoring kernel and filters after one read of the score row from GPU memory, whereas fused mode filters inside the scoring kernel and writes only (key index, score) pairs of candidates. In either mode, a row that exceeds the candidate buffer falls back to an exact selection. Filtering scores before materialization also decouples the memory per query row from the context length, because the fused kernel stores only candidate pairs in a buffer of fixed per-row capacity. A launch under a small budget therefore holds many more query rows, whereas the materialized score matrix of the same chunk splits into groups that shrink as the context grows (Section~\ref{sec:cost}). Consequently, fused mode keeps the default budget at long contexts and leaves the remaining GPU memory to the KV cache. Short prompts, whose score matrix splits into a few large groups, gain little from this decoupling and run at lower cost in modular mode.

\section{Implementation}
\label{sec:impl}

We implement \sysname\ in 950 lines of Python plugin code for vLLM~\cite{kwon2023vllm} and SGLang~\cite{zheng2024sglang}, backed by 1,800 lines of Hopper CUDA and C++: 400 for modular mode, the short-prompt path that adds streaming top-$k$ to the DeepGEMM~\cite{deepseek2025deepgemm} scoring kernel, and 1,400 for fused mode, the long-prompt path. The remaining code comprises 590 lines of Triton~\cite{tillet2019triton} and 1,100 lines of Python for calibration and the layer-streaming harness. All custom CUDA kernels target Hopper GPUs and compile with CUDA 12.9 as PyTorch~\cite{paszke2019pytorch} C++ extensions. We validate key scores and selected indices against FP32 reference computations. We used coding agents to help implement the kernels and benchmarks.

\subsection{GPU Kernels}
\label{sec:impl-kernels}

The CUDA kernels implement the two selection modes of Section~\ref{sec:given}, modular mode for short prompts and fused mode for long prompts, and both modes run in our eight-H200 vLLM~\cite{kwon2023vllm} evaluation. For modular mode, \sysname\ enables DeepGEMM's~\cite{deepseek2025deepgemm} 8- and 16-head kernels alongside 32 and 64 heads, paired with a standalone 512-thread-per-row streaming top-$k$ kernel. That streaming top-$k$ kernel uses vectorized 16-byte loads, a 12,288-entry shared-memory buffer, two blocks per SM, and an on-chip radix fallback for extreme ties. In addition, a portable Triton~\cite{tillet2019triton} path supports all six counts without CUDA compilation, while decoding uses DeepGEMM's paged kernel with zero padding (Section~\ref{sec:impl-serving}).

To remove both the 8-head padding floor and the multi-gigabyte FP32 score matrix of long prompts, fused mode (\texttt{sm90\_fp8\_mqa\_topk}) natively executes layers with $m \in \{2, 4, 8, 16, 32, 64\}$ heads via warpgroup matrix-multiply tiles (\texttt{wgmma}, widths 32 to 128) and filters candidates directly in the epilogue. Inside this kernel, warp-level skip masks and one atomic reservation per warp emit candidate pairs to a compact buffer. Triple-buffered Tensor Memory Accelerator (TMA) loads keep FP8 key scales in shared memory, which avoids re-reading the scales. Traversal from both ends of the context seeds tight lower bounds early; a lightweight second kernel then extracts the exact top-$k$ indices in under 0.4~ms. Whenever extreme ties fill a row's buffer, a per-row overflow flag triggers an exact re-scan of only that row. Because modular mode costs less on short key shards, fused mode dispatches a launch directly to the modular kernels whenever the launch covers fewer than 128K local keys and its score matrix and merge buffers fit the score-matrix budget.

\subsection{Integration with Serving Engines}
\label{sec:impl-serving}

To serve these kernels in vLLM~\cite{kwon2023vllm}, \sysname\ loads as a startup plugin that wraps the post-loading weight hook of vLLM, so the retrained query projections and head weights replace those of the indexer after the FP8 checkpoint is loaded and before vLLM captures CUDA graphs. Each layer is padded with zero heads to the next count that its kernel accepts, and its head weights are rescaled because vLLM normalizes head weights by the padded count. At runtime, the plugin swaps in streaming top-$k$ behind the signature of the vLLM top-$k$ op, and calls outside its contract, such as non-FP32 scores, fall back to the original op. Decoding pads each allocated layer with zero heads to the 32 heads that the paged DeepGEMM~\cite{deepseek2025deepgemm} kernel accepts.

Fused mode must merge two ops that vLLM calls separately. The patched scoring op records its inputs and returns an empty marker tensor, and the patched top-$k$ op recognizes the marker and launches the fused kernel, which writes indices straight into the top-$k$ buffer of vLLM. Because the fused kernel stores 8 bytes per candidate instead of 4 bytes per key, the plugin sizes the row sub-chunks of vLLM by the candidate buffer under the same 512~MB budget. A row that overflows the buffer is rescored with the original kernels. A verification switch reruns every launch unfused and logs any row whose selected scores differ.

Beyond vLLM~\cite{kwon2023vllm}, we port streaming top-$k$ into SGLang~\cite{zheng2024sglang}, where the kernel handles variable-length (ragged) prefill for batched requests of varying lengths. This kernel writes paged key-cache indices directly into the prefill output buffer so that FlashMLA~\cite{deepseek2025flashmla} runs unmodified. Because key caches and decode kernels stay unchanged, CUDA graphs for decoding remain unmodified.

\subsection{Calibration Pipeline}
\label{sec:impl-calib}

Calibration (Section~\ref{sec:calib}) uses only 23 documents and about eight H100 hours per model. On DeepSeek-V3.2~\cite{deepseek2025v32}, calibration samples 4096 query rows and their 8192 largest attention probabilities per layer from 23 documents of 128K tokens, namely seven PG-19 books~\cite{rae2020pg19} and 16 chats packed from LongAlign~\cite{bai2024longalign}. Six books and 14 chats train the query projections and head weights. Of the held-out documents, one book sets the coverage curves and two chats test transfer. Because the 690~GB checkpoint exceeds one H100 GPU, a layer-streaming harness loads one layer at a time, runs all 128K tokens through the layer, and stores 19~GB of records per document.

From these rows, query projections and head weights at $M = \{2, 4, 8, 16, 32\}$ heads initialize from the original heads with the largest mean contribution and train for 8000 steps with batch size 32 and Adam at a learning rate of $10^{-3}$. Row collection and query training take 4.5 and 3.5 H100 hours over 3.0M tokens. This cost lies five orders of magnitude below the 945.8B tokens of DSA indexer training~\cite{deepseek2025v32}.

\section{Evaluation}
\label{sec:eval}

\subsection{Experimental Setup}
\label{sec:setup}

\paragraph{Baselines.} Table~\ref{tab:baselines} lists seven baselines, five indexers and two serving top-$k$ kernels, each group in the order of its first use in the evaluation. Among the indexers, the original indexers of DeepSeek-V3.2 and GLM-5.1~\cite{deepseek2025v32,glm2026glm5} serve as the primary baseline for quality and serving. The other four indexers enter the ablations: a uniform control that retrains the same query projections with one head count in every layer, head pruning~\cite{michel2019sixteen}, IndexCache~\cite{bai2026indexcache}, and HISA~\cite{xu2026hisa}. To isolate kernel latency, kernel benchmarks pair DeepGEMM~\cite{deepseek2025deepgemm} key scoring with vLLM~\cite{kwon2023vllm} and SGLang~\cite{zheng2024sglang} top-$k$ while holding FlashMLA~\cite{deepseek2025flashmla} and the FP8 key cache fixed.

\begin{table}[t]
\centering
\caption{Evaluated indexer and serving-kernel baselines.}
\label{tab:baselines}
\footnotesize
\setlength{\tabcolsep}{3.0pt}
\begin{tabular}{@{}lll@{}}
\toprule
Method & Heads per layer & Top-$k$ selection \\
\midrule
\multicolumn{3}{@{}l}{\emph{Indexer baselines}} \\
Original indexer~\cite{deepseek2025v32,glm2026glm5} & 64 or 32 static heads & Two-pass histogram \\
Uniform retrained (control) & 8, 16, or 32 static & Two-pass histogram \\
Head pruning~\cite{michel2019sixteen} & Top $m$, uncalibrated & Two-pass histogram \\
IndexCache~\cite{bai2026indexcache} & Subset of layers & Cross-layer reuse \\
HISA~\cite{xu2026hisa} & 64 or 32 static & Block pre-filtering \\
\midrule
\multicolumn{3}{@{}l}{\emph{Serving top-$k$ kernels}} \\
vLLM top-$k$~\cite{kwon2023vllm} & Original or $m_l$ & Two-pass histogram \\
SGLang top-$k$~\cite{zheng2024sglang} & Original or $m_l$ & Two-pass radix \\
\midrule
\sysname\ (this work) & Retrained $m_l$ & Single-pass streaming \\
\bottomrule
\end{tabular}
\end{table}

\begin{table}[t]
\centering
\caption{Evaluation benchmarks and calibration documents.}
\label{tab:datasets}
\footnotesize
\setlength{\tabcolsep}{2.5pt}
\begin{tabular}{@{}llrr@{}}
\toprule
Dataset & Task category & Samples & Context \\
\midrule
\multicolumn{4}{@{}l}{\emph{Evaluation benchmarks}} \\
LongBench v2~\cite{bai2025longbenchv2} & Reading comprehension & 100 & 128K \\
InfiniteBench MC~\cite{zhang2024infinitebench} & Reading comprehension & 100 & 128K \\
RULER VT~\cite{hsieh2024ruler} & Multi-hop reasoning & 100 & 128K \\
RULER CWE~\cite{hsieh2024ruler} & Common-word extraction & 100 & 128K \\
RULER FWE~\cite{hsieh2024ruler} & Frequent-word extraction & 100 & 128K \\
HELMET ICL~\cite{yen2025helmet} & Many-shot classification & 100 & 128K \\
InfiniteBench En.Sum~\cite{zhang2024infinitebench} & Book summarization & 100 & 128K \\
PG-19~\cite{rae2020pg19} & Language modeling & 6 & 32K--1M \\
\midrule
\multicolumn{4}{@{}l}{\emph{Calibration documents}} \\
PG-19~\cite{rae2020pg19}, LongAlign~\cite{bai2024longalign} & Query retraining & 20 & 128K \\
PG-19~\cite{rae2020pg19} & Coverage curves & 1 & 128K \\
LongAlign~\cite{bai2024longalign} & Chat transfer test & 2 & 128K \\
\bottomrule
\end{tabular}
\end{table}

\paragraph{Datasets.} Table~\ref{tab:datasets} lists eight evaluation benchmarks and, in a separate group, the 23 calibration documents of Section~\ref{sec:impl-calib}. The eight benchmarks come from LongBench v2~\cite{bai2025longbenchv2}, InfiniteBench~\cite{zhang2024infinitebench}, RULER~\cite{hsieh2024ruler}, HELMET~\cite{yen2025helmet} (over TREC~\cite{li2002trec} and Banking77~\cite{casanueva2020banking77}), and PG-19~\cite{rae2020pg19}, and cover reading comprehension, multi-hop reasoning, word aggregation, in-context classification, summarization, and language modeling. To match deployment prompts, evaluation uses each model's chat template with middle truncation at 128K tokens, except RULER and HELMET which retain native templates. The calibration documents are PG-19~\cite{rae2020pg19} books and chats packed from LongAlign~\cite{bai2024longalign}, and no calibration document serves as a benchmark. Twenty documents retrain the query projections and head weights. Of the three held-out documents, one book sets the coverage curves, and two chats test whether an allocation transfers to chat prompts. All evaluation books and benchmarks are disjoint from these documents.

\begin{table}[t]
\centering
\caption{Evaluated sparse-attention models.}
\label{tab:backbones}
\footnotesize
\setlength{\tabcolsep}{2.2pt}
\begin{tabular}{@{}lcrrrr@{}}
\toprule
Model & \shortstack{Params\\(active)} & Layers & \shortstack{Attention\\heads} & \shortstack{Indexer\\heads} & \shortstack{Native\\window} \\
\midrule
DeepSeek-V3.2~\cite{deepseek2025v32config} & 671B (37B) & 61 & 128 & 64 & 160K \\
GLM-5.1~\cite{zai2026glm51config} & 744B (40B) & 78 & 64 & 32 & 196K \\
\bottomrule
\end{tabular}
\end{table}

\begin{figure*}[t]
\centering
\includegraphics[width=\textwidth]{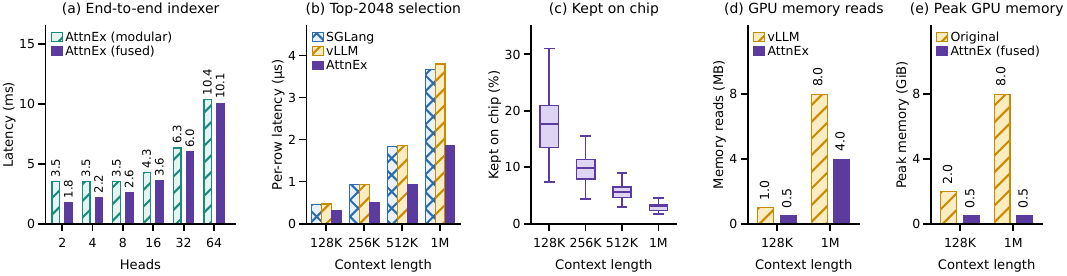}
\caption{Indexer kernels.}
\label{fig:kernels}
\end{figure*}

\paragraph{Models.} Table~\ref{tab:backbones} summarizes DeepSeek-V3.2~\cite{deepseek2025v32} and GLM-5.1~\cite{glm2026glm5}, reporting total and active mixture-of-experts (MoE) parameters, attention geometry, and the native context window, i.e., the longest prompt that each model serves without a context extension. Both pair MLA attention with a DSA indexer ($d = 128$, $k = 2048$). Kernel microbenchmarks use the 64-head indexer of DeepSeek-V3.2. All other experiments run both models and replace only the indexer.

\begin{table}[t]
\centering
\caption{Hardware and software platforms.}
\label{tab:platform}
\footnotesize
\setlength{\tabcolsep}{2.5pt}
\begin{tabular}{@{}llll@{}}
\toprule
Server & GPUs (memory) & Software stack & Role \\
\midrule
Serving & $8\times$ H200 (141~GB) & CUDA 12.9, vLLM 0.32 & 8-GPU TP \\
Profiling & $4\times$ H100 (94~GB) & CUDA 12.9, SGLang & Kernels, quality \\
\bottomrule
\end{tabular}
\end{table}

\paragraph{Platform.} Table~\ref{tab:platform} summarizes the two GPU servers used in our evaluation: an eight-H200 server for end-to-end tensor-parallel serving and a four-H100 server for calibration, quality evaluation, and isolated kernel profiling. The serving server runs NVIDIA H200~\cite{nvidia2024h200} GPUs with PyTorch~\cite{paszke2019pytorch} 2.13 and vLLM~\cite{kwon2023vllm} 0.32. The profiling server runs NVIDIA H100~\cite{nvidia2022h100} GPUs with PyTorch 2.14 and SGLang~\cite{zheng2024sglang}. Single-GPU runs use the layer-streaming harness of Section~\ref{sec:impl-calib} with DeepGEMM~\cite{deepseek2025deepgemm}, FlashMLA~\cite{deepseek2025flashmla}, and vLLM and SGLang top-$k$.

\paragraph{Serving configurations.} We serve the full FP8 checkpoints of both models in vLLM~\cite{kwon2023vllm} across eight H200 GPUs with tensor parallelism~\cite{shoeybi2019megatron} from 32K to 1M prompt tokens, loading our plugin in a fresh vLLM instance for every run. Both selection modes run at every length, which shows where the short-prompt modular mode and the long-prompt fused mode each pay off. The runs without context extension reach 160K tokens on DeepSeek-V3.2~\cite{deepseek2025v32} and 196K tokens on GLM-5.1~\cite{glm2026glm5}. At these lengths and shorter, runs use DeepSeek's FP8 key cache, 16,384-token prefill chunks, CUDA graphs, and the default 512~MB score-matrix budget of vLLM on held-out PG-19 prompts~\cite{rae2020pg19}. At 1M tokens, the original models and \sysname\ extend rotary embeddings and shard the FP8 key cache across GPUs with decode context parallelism~\cite{liu2024ringattention}. These 1M-token runs use 8192-token chunks without CUDA graphs and test score-matrix budgets of 512 and 8192~MB.

\paragraph{Metrics.} Quality is measured by held-out attention coverage, paired task accuracy, and per-token cross-entropy loss, while efficiency is measured by kernel latency and serving-engine time to first token (TTFT), time per output token (TPOT), and throughput. Attention coverage (Section~\ref{sec:coverage}) is measured per layer on a held-out 128K-token document. For 4096 query rows sampled at positions beyond 4096, the frozen model records the head-averaged attention distribution, kept as its 8192 largest probabilities. Coverage is the probability mass on the top 2048 keys of the indexer under test, averaged over these rows. For task accuracy, multiple-choice benchmarks score option-letter log-likelihood after one prefill, and RULER~\cite{hsieh2024ruler} measures answer-token accuracy, each paired item by item between the original and allocated indexers. Cross-entropy loss is the per-token next-token loss on full PG-19~\cite{rae2020pg19} books and on the reference summaries of InfiniteBench~\cite{zhang2024infinitebench} summarization under teacher forcing. For efficiency, kernel benchmarks time each kernel with CUDA events over 10 to 20 runs after warm-up on one H100 GPU. Serving experiments record TTFT and TPOT from vLLM~\cite{kwon2023vllm} engine timestamps and measure prompt throughput over the batch completion time.

\subsection{Indexer Kernels}
\label{sec:eval-kernels}

We first measure the two indexer kernels in isolation, since a serving engine mixes their cost with attention, MoE layers, and communication. On one H100 GPU with the 64-head indexer of DeepSeek-V3.2~\cite{deepseek2025v32}, we time the whole indexer from 2 to 64 heads at 128K keys, time top-2048 selection from 128K to 1M keys, and profile the GPU memory traffic and peak memory of both selection modes.

Figure~\ref{fig:kernels} shows that both kernels outrun their production counterparts by moving fewer bytes through GPU memory. The fused indexer keeps getting faster down to 2 heads, up to $1.99\times$ faster than modular mode at the 8-head floor of DeepGEMM~\cite{deepseek2025deepgemm}, and streaming top-$k$ is about $2\times$ faster than the kernels of vLLM~\cite{kwon2023vllm} and SGLang~\cite{zheng2024sglang} at 1M tokens. Because the running lower bound keeps only a small share of each row on chip, streaming top-$k$ reads each row once, and NVIDIA's Nsight Compute profiler measures half the GPU memory reads of the vLLM kernel. Fused mode never writes the score matrix, which cuts the peak GPU memory of the indexer by up to $16\times$, and returns exact top-$k$ indices in all 55 tested configurations.

\subsection{Capacity by Layer}
\label{sec:eval-capacity}

\begin{figure}[t]
\centering
\includegraphics[width=\columnwidth]{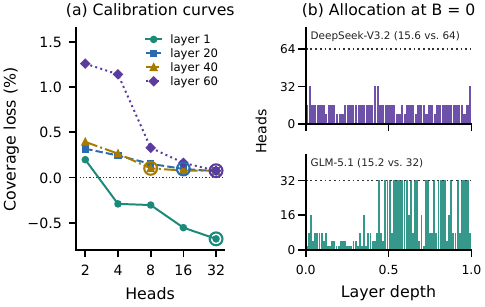}
\caption{Coverage curves and allocations by layer.}
\label{fig:capacity}
\end{figure}

We next test the premise of allocation, namely that layers need different head counts. A model whose layers all needed the same count would leave nothing to allocate. For each layer, we retrain the indexer at the five candidate counts of $M$ and measure its coverage curve on a held-out \mbox{PG-19}~\cite{rae2020pg19} book. Algorithm~\ref{alg:alloc} then allocates heads at $B = 0$, the budget at which the allocated indexer matches the summed coverage of the original indexer.

Figure~\ref{fig:capacity} confirms this premise. In Figure~\ref{fig:capacity}(a), layer 1 of DeepSeek-V3.2~\cite{deepseek2025v32} exceeds the original coverage with four heads, layers 20 and 40 gain little beyond 8 to 16 heads, and layer 60 keeps gaining coverage up to 32 heads, so any uniform count over-provisions some layers and starves others. The circles mark the allocated counts, and layer 1 still receives 32 heads because its extra coverage offsets the loss of layers that run fewer heads under the summed budget. In Figure~\ref{fig:capacity}(b), the allocator gives 8 heads to 11 layers of DeepSeek-V3.2, 16 heads to 46, and 32 heads to 4, whereas GLM-5.1~\cite{glm2026glm5} receives 2 to 16 heads in 51 layers and keeps all 32 original heads in the other 27. The mean falls to 15.6 heads per layer on DeepSeek-V3.2 and 15.2 on GLM-5.1, about a quarter and a half of the original counts.

\subsection{Long-Context Quality}
\label{sec:eval-quality}
\label{sec:eval-lm}

Allocation pays off only if the allocated indexers keep the quality of the original indexers, because an indexer that changes the answers of a model turns a faster model into a different one. On four H100 GPUs, we run both models at $B = 0$ and compare the original and allocated indexers on the same inputs at three levels, namely answers on eight 128K-token benchmarks, attention coverage on prompts unlike the calibration data, and next-token loss at every position of a book.

Figure~\ref{fig:opener}(b) pairs the two indexers item by item and finds no significant difference on any of the eight benchmarks. McNemar tests give $p \ge 0.25$ on the multiple-choice items of LongBench v2~\cite{bai2025longbenchv2}, InfiniteBench~\cite{zhang2024infinitebench}, and HELMET~\cite{yen2025helmet}, and 95\% bootstrap intervals contain zero for RULER~\cite{hsieh2024ruler} and summarization loss. The $B = 0$ allocations thus keep the long-context quality of DeepSeek-V3.2~\cite{deepseek2025v32} and GLM-5.1~\cite{glm2026glm5}, so the speedups of \sysname\ come at no measurable cost in quality.

\begin{figure}[t]
\centering
\includegraphics[width=\columnwidth]{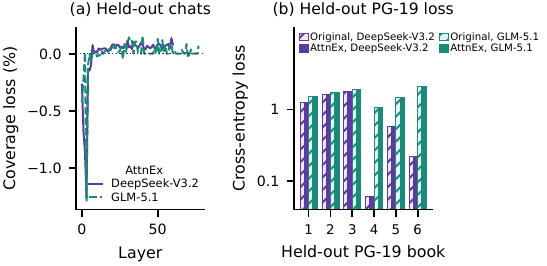}
\caption{Chat coverage and PG-19 loss of both models.}
\label{fig:quality}
\end{figure}

Figure~\ref{fig:quality} covers the two conditions that item accuracy can miss. On two held-out multi-turn chats, mean per-layer coverage stays within 0.017\% of the original indexer on DeepSeek-V3.2~\cite{deepseek2025v32} and within 0.0002\% on GLM-5.1~\cite{glm2026glm5}. On six held-out PG-19~\cite{rae2020pg19} books, full-book next-token loss rises by at most 0.0002 and 0.0008, and per-book differences stay within 0.001 and 0.003 against original losses of 0.06 to 2.08. The allocations therefore transfer to chat prompts without recalibration and select the keys that every position of a long input needs, not only those that decide a benchmark answer.

\subsection{Whole-Model Prefill Attribution}
\label{sec:eval-e2e}

\begin{figure}[t]
\centering
\includegraphics[width=\columnwidth]{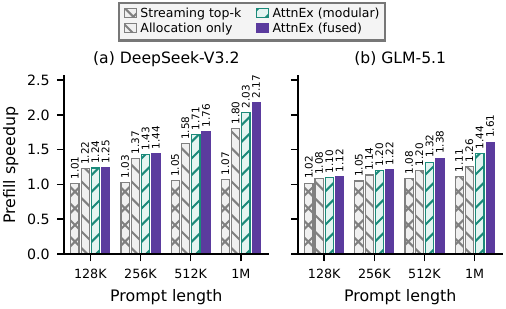}
\caption{Whole-model H100 prefill speedup by component.}
\label{fig:prefill}
\label{fig:attribution}
\end{figure}

\begin{figure}[t]
\centering
\includegraphics[width=\columnwidth]{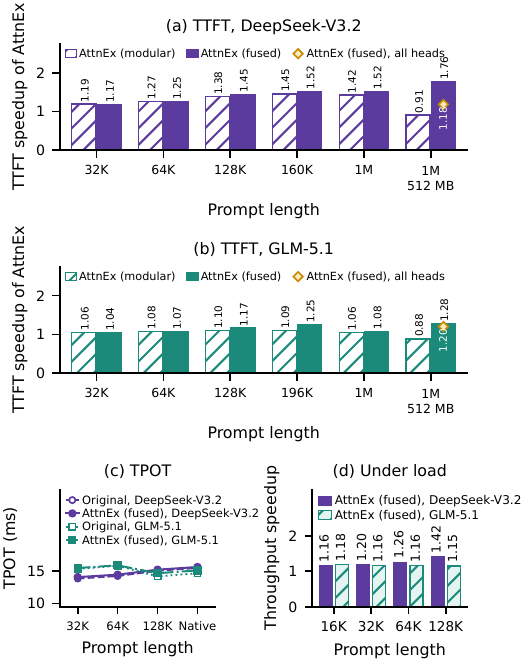}
\caption{Serving in vLLM on eight H200 GPUs.}
\label{fig:serving}
\end{figure}

We then attribute whole-model prefill time to each mechanism, because a kernel speedup matters only in proportion to the share of prefill that the indexer takes. On one H100 GPU, we compose measured latencies of all modules over 4096-token chunks and compare four variants with the original indexer: streaming top-$k$ alone, allocation alone, and \sysname\ in modular and in fused mode.

Figure~\ref{fig:prefill} shows that both contributions add to the prefill speedup. Allocation supplies most of the gain, streaming top-$k$ a smaller share, and fused mode the rest from 128K tokens on, for $2.17\times$ on DeepSeek-V3.2~\cite{deepseek2025v32} and $1.61\times$ on GLM-5.1~\cite{glm2026glm5} at 1M tokens, whereas modular mode, which keeps the DeepGEMM~\cite{deepseek2025deepgemm} scoring kernel, stays slightly faster on shorter prompts (Figure~\ref{fig:serving}(a) and (b)). The gain grows with prompt length because indexer scoring is quadratic in length, and GLM-5.1 gains less because its allocation keeps all 32 original heads in 27 of 78 layers.

\subsection{Serving on Eight H200 GPUs}
\label{sec:eval-serving}

Kernel gains must survive a production serving engine, where tensor parallelism, chunked prefill, and decoding add their own costs. We serve the full FP8 checkpoints of both models in vLLM~\cite{kwon2023vllm} on eight H200 GPUs from 32K to 1M prompt tokens and measure TTFT, TPOT, prompt throughput under concurrent requests, and the completion time of three 1M-token requests under two score-matrix budgets.

Figure~\ref{fig:serving} shows that the kernel gains survive tensor-parallel serving. Within the native context windows, \sysname\ improves TTFT by up to $1.52\times$ on DeepSeek-V3.2~\cite{deepseek2025v32} and $1.25\times$ on GLM-5.1~\cite{glm2026glm5}, mostly through allocation, and the crossover from modular to fused mode lies at 128K tokens, which supports the dispatch threshold of Section~\ref{sec:impl-kernels}. At 1M tokens under the default 512~MB budget, the original and modular indexers split each chunk into many small groups of query rows, whereas fused mode, built for this case, runs fewer and larger launches and raises the gain to $1.76\times$ and $1.28\times$, or to $1.18\times$ and $1.20\times$ with all original heads. Decoding stays within 5\% of the original TPOT because a decoding step is bound by key-cache and MoE weight reads, and the prompt throughput of 4 to 32 concurrent requests rises by up to $1.42\times$ and $1.18\times$.

\begin{figure}[t]
\centering
\includegraphics[width=\columnwidth]{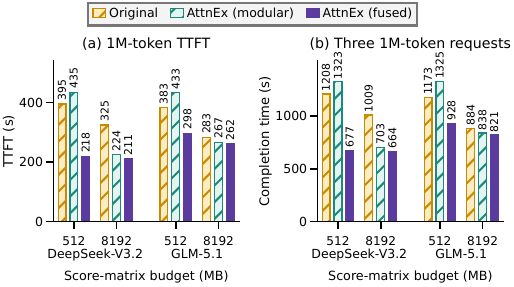}
\caption{Score-matrix budget and three 1M-token requests.}
\label{fig:memconc}
\end{figure}

Figure~\ref{fig:memconc} tests whether a larger score-matrix budget could rescue the original indexer at 1M tokens, where the score matrix and the KV cache share GPU memory. Raising the budget from 512 to 8192~MB removes the splitting and cuts the TTFT of the original DeepSeek-V3.2~\cite{deepseek2025v32} indexer from 395 to 325~s, but the larger budget shrinks the KV cache from 3.07 to 2.43 million-token requests. Fused mode keeps the default budget and a TTFT of 218~s and thus finishes three concurrent 1M-token requests $1.49\times$ faster than the original indexer at 8192~MB while keeping room for all three. On GLM-5.1~\cite{glm2026glm5}, the original indexer at 8192~MB finishes 5\% sooner than fused mode at the default budget but holds 2.78 instead of 3.75 million-token requests, so a larger budget buys speed for the original indexer only by giving up KV-cache capacity.

\subsection{Ablation Studies}
\label{sec:eval-ablation}

The ablations probe the design choices behind allocation, each of which has a simpler alternative that a deployment might prefer. We sweep the one parameter of the allocator, remove the retraining step, compare allocation with three other ways to cut scoring work, and test the allocations outside their calibration setting.

\begin{figure}[t]
\centering
\includegraphics[width=\columnwidth]{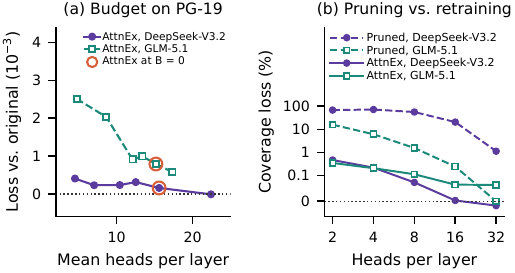}
\caption{Budget sensitivity and head pruning.}
\label{fig:ablation}
\end{figure}

Figure~\ref{fig:ablation}(a) sweeps the coverage-loss budget $B$ from $-0.01$ to $0.1$ and shows that $B$ trades a small and predictable loss for fewer heads. The mean head count falls below five per layer and raises the 1M-token TTFT speedup of DeepSeek-V3.2~\cite{deepseek2025v32} on eight H200 GPUs to $1.99\times$, while PG-19 loss rises by at most 0.0025 and tracks summed coverage loss with Spearman $\rho$ of 0.84 and 0.96, which supports the summed budget of Eq.~\eqref{eq:alloc}. Figure~\ref{fig:ablation}(b) shows that retraining is required, because pruning the original heads of DeepSeek-V3.2 to 8 by importance loses 56.5\% of coverage per layer, against at most 0.07\% after retraining.

\begin{figure}[t]
\centering
\includegraphics[width=\columnwidth]{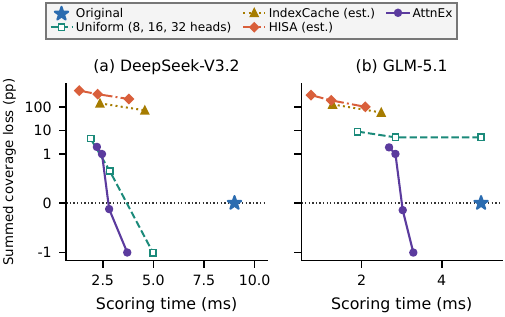}
\caption{Scoring time and coverage of indexer variants.}
\label{fig:uniform}
\end{figure}

Figure~\ref{fig:uniform} runs these three alternatives on the same query rows of both models, namely uniform head counts, the cross-layer reuse of IndexCache~\cite{bai2026indexcache}, and the block filtering of HISA~\cite{xu2026hisa}, with scoring times derived from measured DeepGEMM~\cite{deepseek2025deepgemm} times at 128K keys. \sysname\ reaches each coverage level at the lowest scoring time, for example the coverage of 32 uniform heads on DeepSeek-V3.2~\cite{deepseek2025v32} in 3.71~ms instead of 4.98~ms. Reuse and block filtering lose over 50 summed percentage points of coverage, because attended keys shift across layers and mean-pooled blocks blur rotary phase.

\begin{figure}[t]
\centering
\includegraphics[width=\columnwidth]{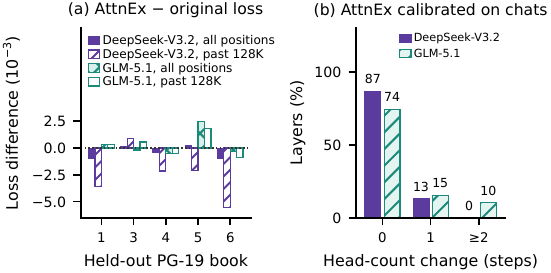}
\caption{AttnEx beyond its calibration length and domain.}
\label{fig:robustness}
\end{figure}

Figure~\ref{fig:robustness} shows that one calibration per model suffices. In Figure~\ref{fig:robustness}(a), we run both indexers over five held-out PG-19~\cite{rae2020pg19} books at the 160K and 196K native windows, beyond the 128K calibration length, and measure next-token loss over all positions and over the positions past 128K. Mean loss over all positions stays within 0.0004 of the original indexers, and past 128K the allocated DeepSeek-V3.2~\cite{deepseek2025v32} indexer even lowers loss by 0.0025 on average. In Figure~\ref{fig:robustness}(b), we measure the coverage curves on the two held-out chats instead of a book and rerun Algorithm~\ref{alg:alloc} at $B = 0$. The chat-based allocation picks the same head count in 87\% and 74\% of layers and stays within one candidate step in every layer of DeepSeek-V3.2 and in 90\% of those of GLM-5.1~\cite{glm2026glm5}, so calibration on books transfers to chat prompts.

\section{Related Work}
\label{sec:related}

\paragraph{Trainable sparse attention.} Long-context architectures trade indexing overhead against token-selection granularity during prefill. Early sparse transformers used fixed patterns~\cite{child2019sparse,beltagy2020longformer,zaheer2020bigbird}, hashing or clustering~\cite{kitaev2020reformer,roy2021routing}, or retrieval caches~\cite{wu2022memorizing,mohtashami2023landmark}. Recent trainable sparse-attention designs integrate top-$k$ selection directly into pretraining: NSA~\cite{yuan2025nsa} and MoBA~\cite{lu2025moba} route queries to coarse contiguous key blocks for hardware efficiency at the expense of token-level precision, whereas DSA~\cite{deepseek2025v32,glm2026glm5} restores token-level precision with a uniform multi-head indexer that dominates prefill. Recent work accelerates DSA in three directions: IndexCache~\cite{bai2026indexcache} reuses selected token indices across adjacent layers, losing coverage when attended keys shift across layers (Section~\ref{sec:eval-ablation}); HISA~\cite{xu2026hisa} filters mean-pooled key blocks before fine scoring, which can exclude relevant keys before token-level refinement (Section~\ref{sec:eval-ablation}); and MISA~\cite{zhou2026misa} routes indexer heads dynamically per query. \sysname\ calibrates per-layer counts once from coverage, avoiding staleness, block-pooling loss, runtime routing, and edits to the key cache.

\paragraph{Inference-time KV-cache selection.} Training-free methods accelerate dense-attention models by evicting or selecting KV-cache entries at inference time without retraining. Eviction policies retain heavy hitters~\cite{zhang2023h2o}, attention sinks~\cite{xiao2024streamingllm}, or prompt-guided tokens~\cite{li2024snapkv}, permanently discarding keys that later queries may require. Dynamic retrieval selectors avoid permanent eviction by scoring page bounds~\cite{tang2024quest}, partial query dimensions~\cite{ribar2024sparq}, or head-specific sparse patterns~\cite{jiang2024minference}, or by offloading keys to external nearest-neighbor indices~\cite{bertsch2023unlimiformer,xiao2024infllm,liu2024retrievalattention}. Closer to our layer-wise sizing insight, PyramidKV~\cite{cai2024pyramidkv} and DuoAttention~\cite{xiao2025duoattention} vary KV-cache budgets across layers via fixed pyramidal schedules or retrieval-head masks, modifying dense KV caches rather than a key-scoring indexer. \sysname\ keeps trainable token selection and an unmodified FP8 key cache, sizing each layer's indexer by coverage.

\paragraph{Head pruning and per-layer resource allocation.} Sizing capacity unevenly across layers works whenever structural units contribute nearly independently to quality. Head pruning~\cite{michel2019sixteen,voita2019analyzing} removes attention heads by importance, while mixed-precision quantization~\cite{dong2019hawq} assigns per-layer bit widths based on how much precision affects each layer. Prior work ranks increases in capacity by gain per unit of cost~\cite{fox1966marginal}. Pruning original indexer heads without retraining collapses coverage because the original heads rank keys through one weighted sum (Section~\ref{sec:eval-ablation}). \sysname\ retrains query projections and head weights at each candidate count before assigning heads.

\paragraph{Top-$k$ selection and serving systems.} High-throughput long-context serving depends on both GPU attention kernels and request-level scheduling. IO-aware attention and FP8 matrix-multiply kernels including FlashAttention~\cite{dao2022flashattention,dao2024flashattention2,shah2024flashattention3}, FlexAttention~\cite{dong2024flexattention}, FlashInfer~\cite{ye2025flashinfer}, DeepGEMM~\cite{deepseek2025deepgemm,micikevicius2022fp8}, and FlashMLA~\cite{deepseek2025flashmla} minimize memory traffic for dense and sparse attention. Exact GPU top-$k$ kernels such as AIR top-$k$~\cite{zhang2023airtopk}, RadiK~\cite{li2024radik}, vLLM~\cite{kwon2023vllm}, and SGLang~\cite{zheng2024sglang} read full FP32 score rows from GPU memory at least twice to build histograms or radix passes before gathering indices, whereas ECHO~\cite{liu2026echo} offloads the KV cache to host memory and overlaps lossless prefetching with indexing, leaving the indexer and top-$k$ selection unchanged. Schedulers such as Orca~\cite{yu2022orca}, Sarathi-Serve~\cite{agrawal2024sarathi}, DistServe~\cite{zhong2024distserve}, Splitwise~\cite{patel2024splitwise}, and Mooncake~\cite{qin2025mooncake} leave each chunk's quadratic indexing intact. \sysname\ complements these systems by shrinking indexer scoring and by selecting the top $k$ keys in fused mode without writing the score matrix to GPU memory.

\section{Conclusion}
\label{sec:conclusion}

This paper presented Attention Express (\sysname), a per-layer indexer that gives each layer only as many heads as its attention coverage requires and fuses key scoring with exact top-$k$ selection to keep the score matrix out of GPU memory. For quality, \sysname\ keeps two production models, DeepSeek-V3.2 and GLM-5.1, comparable to their original indexers on eight 128K-token benchmarks while running about 15 indexer heads per layer instead of 64 and 32, as measured on four NVIDIA H100 GPUs. On efficiency, \sysname\ reaches each of its coverage levels at lower scoring time than all five indexer baselines and selects keys faster than both top-$k$ kernel baselines from 128K to 1M tokens. At serving scale, \sysname\ improves TTFT in vLLM on eight NVIDIA H200 GPUs by up to $1.52\times$ within the native context windows and by $1.76\times$ at 1M tokens under the default 512~MB score-matrix budget, which leaves room for three 1M-token requests in the KV cache.

{\footnotesize \bibliographystyle{acm}
\bibliography{refs}}

\end{document}